\documentclass[a4paper,fleqn]{cas-dc}
\usepackage{graphicx} 
\usepackage[version=4]{mhchem} 
\usepackage{siunitx} 
\usepackage{caption} 
\usepackage{subcaption} 
\usepackage{amsmath} 
\usepackage[backend=biber,style=numeric-comp,autocite=plain,sorting=none,block=ragged,giveninits=true]{biblatex} 
\usepackage{standalone} 
\usepackage{tikz}
\usetikzlibrary{
    positioning,
    arrows.meta,
    shapes.geometric,
    calc
}
\usepackage{float} 
\usepackage{hyperref} 
\hypersetup{colorlinks=true, urlcolor=blue, linkcolor=blue, citecolor=blue, hypertexnames=false}
\usepackage{xspace} 
\usepackage{microtype} 
\usepackage[most]{tcolorbox} 
\newtcolorbox{note}{
  colback=gray!10,   
  colframe=gray!50,  
  title=Note,       
  fonttitle=\bfseries
  }
\usepackage{placeins} 
\usepackage{lipsum}

\DeclareSIUnit\MeV{\mega\electronvolt}
\DeclareSIUnit\b{b} 
\DeclareSIUnit\n{neutrons} 
\DeclareSIUnit\p{protons}

\newcommand{\tcmnormal}{\allowbreak$\mathrm{^{100}Mo(p,{2n})^{99m}Tc}$\xspace}

\newcommand{\tcmdineutron}{\allowbreak$\mathrm{^{100}Mo(p,\,^{2}n)^{99m}Tc}$\xspace}
\newcommand{\tcmx}{\allowbreak$\mathrm{^{100}Mo(p,\,x)^{99m}Tc}$\xspace}

\newcommand{\tc}{\ensuremath{\mathrm{^{99m}Tc}}\xspace}
\newcommand{\mo}{\ensuremath{\mathrm{^{99}Mo}}\xspace}

\newcommand{\siMeV}[1]{\SI{#1}{\MeV}}
\newcommand{\simu}[1]{\SI{#1}{\micro\m}}
\newcommand{\Eth}{\ensuremath{E_\mathcal{T}}\xspace}
\newcommand{\Ethnn}{\ensuremath{E_{\mathcal{T},\mathrm{^2n}}}\xspace}
\newcommand{\Amog}{\ensuremath{A_{\mathrm{(p,\gamma)}}}\xspace}
\newcommand{\Amo}{\ensuremath{A_\mathrm{Mo}}\xspace}
\newcommand{\Atc}{\ensuremath{A_\mathrm{Tc}}\xspace}
\newcommand{\Atccorr}{\ensuremath{\tilde{A}_\mathrm{Tc}}\xspace}

\newcommand{\lmo}{\ensuremath{\lambda_\mathrm{Mo}}\xspace}
\newcommand{\ltc}{\ensuremath{\lambda_\mathrm{Tc}}\xspace}

\newcommand{\Aabove}{\ensuremath{A_{E>E_\mathcal{T}}}\xspace}
\newcommand{\tEoB}{\ensuremath{t_\mathrm{EoB}}\xspace}
\newcommand{\tSoB}{\ensuremath{t_\mathrm{SoB}}\xspace}

\newcommand{\expb}[1]{\exp\left(#1\right)}

\begin{document}

\let\WriteBookmarks\relax
\def\floatpagepagefraction{1}
\def\textpagefraction{.001}
\shorttitle{Sub-Threshold 99mTc Production Suggests Formation of a Bound Dineutron State}
\shortauthors{L. Eggimann et~al.}

\title [mode = title]{\texorpdfstring{
  Sub-Threshold \tc Production Suggests Formation of a Bound Dineutron State}{
  Sub-Threshold 99mTc Production Suggests Formation of a Bound Dineutron State}}

\author[1]{L. Eggimann}[orcid=0009-0006-3460-2095]
\credit{Conceptualization, Data curation, Formal analysis, Investigation, Methodology, Software, Visualization, Writing – original draft}
\cormark[1]
\ead{lars.eggimann@unibe.ch}

\author[3]{B. Bondar}[orcid=0000-0002-9366-6711]
\credit{Investigation, Writing – review and editing}
\author[1,2]{G. Dellepiane}[orcid=0000-0002-2103-7641]
\credit{Conceptualization, Investigation, Methodology, Validation, Writing – review and editing}
\author[1]{A. Gottstein}[orcid=0000-0002-9655-2728]
\credit{Investigation, Methodology, Writing – review and editing}
\author[1]{S. Juillerat}[orcid=0009-0009-5522-9578]
\credit{Investigation, Methodology, Formal analysis, Writing – review and editing}
\author[1]{E. Kasanda}[orcid=0000-0001-6479-6827]
\credit{Conceptualization, Investigation, Methodology, Validation, Writing – review and editing}
\author[1]{I. Mateu}[orcid=0000-0001-8374-0351]
\credit{Conceptualization, Investigation, Methodology, Validation, Writing – review and editing}
\author[4]{I. Melnyk}[]
\credit{Investigation, Writing – review and editing}
\author[5,4]{N. Sakhno}[orcid=0000-0002-4138-8633]
\credit{Investigation, Writing – review and editing}
\author[4]{S. Spivak}[]
\credit{Investigation, Writing – review and editing}
\author[4]{R. Yermolenko}[orcid=0009-0009-7049-6295]
\credit{Investigation, Writing – review and editing}

\author[4,5]{I. Kadenko}[orcid=0000-0001-8766-4229]
\credit{Conceptualization, Investigation, Methodology, Resources, Supervision, Project administration, Funding acquisition, Writing – review and editing}
\author[1]{S. Braccini}[orcid=0000-0002-6212-897X]
\credit{Conceptualization, Investigation, Methodology, Resources, Supervision, Project administration, Funding acquisition, Writing – review and editing}

\affiliation[1]{
    organization={Albert Einstein Center for Fundamental Physics (AEC), Laboratory for High Energy Physics (LHEP), University of Bern},
    city={Bern},
    country={Switzerland}}
\affiliation[2]{
     organization={Tera-Care Foundation},
     addressline={Chemin du Coq-d'Inde 8a},
    city={Cologny},
    country={Switzerland}}
\affiliation[3]{organization ={Radiopharmaceutical Production Department, Clinical Hospital ''Feofaniya''},
    city={Kyiv},
    country={Ukraine}}              
\affiliation[4]{organization={Department of Nuclear and High Energy Physics, Faculty of Physics, Taras Shevchenko National University of Kyiv}, city={Kyiv}, country = {Ukraine}}
\affiliation[5]{organization={International Nuclear Safety Center of Ukraine of Taras Shevchenko National University of Kyiv},
    city={Kyiv},
    country={Ukraine}}

\cortext[cor1]{Corresponding author}

\begin{abstract}
We investigate the possible formation of a bound dineutron $^2\mathrm{n}$ via the \tcmdineutron nuclear reaction by performing sub-threshold cross-section measurements of the \tcmnormal nuclear reaction. The escape of a dineutron in the outgoing channel would effectively lower the \siMeV{7.8} threshold of the \tcmnormal reaction by its binding energy. Following the irradiation of highly enriched \ce{^{100}Mo} targets with proton beams below the threshold energy, significant \tc activity was observed, after accounting for all known proton and neutron-induced nuclear reactions as background contributions. This observation suggests the formation of a bound dineutron state.
Combining our experimental observations with upper limits obtained from Big Bang nucleosynthesis calculations reported in previous studies, we constrain the dineutron binding energy to \mbox{$\siMeV{1.5(7)} \lesssim B_{^2\mathrm{n}} \lesssim \siMeV{2.5}$}.

\end{abstract}


\maketitle

\section{Introduction}
The deuteron, consisting of a proton and a neutron, is the only experimentally established bound two-nucleon system in free space, with a binding energy of \siMeV{2.2}. In contrast, its charge-symmetric bound state counterparts, the dineutron (\,$^2\mathrm{n}$ neutron-neutron system) and the diproton (\,$^2\mathrm{p}$ proton-proton system), are not generally known to exist as bound systems in free space. Nevertheless, the possible existence of a bound dineutron in free space is not ruled out by calculations from first principles based on Quantum Chromodynamics \cite{nplqcdcollaborationDeuteronExoticTwobody2012} or by Effective Field Theory \cite{hammerConstraintsPossibleDineutron2014}. Going beyond the free two-neutron system, a different theoretical approach was taken by A.B. Migdal, who showed that a dineutron can exist within the nuclear potential well of a heavy nucleus, occupying a single particle state, near the surface of the residual nucleus but outside its nuclear volume \cite{migdalTwoInteractingParticles1973}.

Experimental observation of a bound dineutron remains an open and long-standing question in nuclear physics with early experiments shown in \cite{cohenExperimentalSearchStable1953, colbyPossibleResultsNew1946} and is still an ongoing endeavour~\cite{kadenkoDelayed160TbRadioactivity2023,kadenkoFormationBoundDineutrons2024,kadenkoFormationLongLivedNuclear2024a,kadenkoStatisticallySignificantObservation2020,nguyenSearchBoundDineutron2022}. Recent investigations by N. Dzysiuk and I. M. Kadenko focused on the possible formation of a bound dineutron in the outgoing channel of various nuclear reactions \cite{dzysiukCandidatenucleiObservationBound2024,dzysiukCandidatenucleiObservationBound2025,dzysiukCandidatenucleiObservationBound2026}.

In this work, we study the \tcmx nuclear reaction, with $x=\{\mathrm{ {2n}}, \, ^2\mathrm{n}\}$ as a possible channel for bound dineutron formation, where the bound state of the two neutron system is represented by $^2\mathrm{n}$. The \tcmnormal reaction has a kinetic proton energy threshold of \mbox{$\Eth = \siMeV{7.8}$}~\cite{QValueCalculatorQCalc}. However, if the dineutron exists, the energy threshold for the dineutron reaction would be effectively lowered by the binding energy of the dineutron $B_{^2\mathrm{n}}$ leading to direct production of \tc below the $(\mathrm{p,{2n}})$ reaction threshold:
\begin{equation}\label{eq:binding_energy}
  \Ethnn = \Eth - B_{^2\mathrm{n}}\ .
\end{equation}

From a study investigating the effects of a bound dineutron on Big Bang Nucleosynthesis (BBN), it was concluded that the binding energy of the dineutron is constrained to $B_{^2\mathrm{n}} \lesssim \siMeV{2.5}$ \cite{knellerEffectBoundDineutrons2004} since a binding energy larger than \siMeV{2.5} would lead to effects on BBN that are not experimentally observed. Therefore, the reaction threshold \Ethnn for the \tcmdineutron reaction is expected to be $\Ethnn \gtrsim \siMeV{5.3}$.

The production of \tc through proton-induced reactions on molybdenum has previously been investigated at our facility in the context of optimising its production for nuclear medicine applications \cite{DellepianeTcPaperSubmitted}. Building on this work, the present study extends the investigation towards lower proton energies, below the threshold of the \tcmnormal reaction, to explore the possibility of \tc production through a bound dineutron channel.

The reaction studied in this work is also discussed by Dzysiuk et al. \cite{dzysiukCandidatenucleiObservationBound2026}, where the authors investigated $\mathrm{(p,\,^{2}n)}$ and $\mathrm{(p,\,^{2}n+n)}$ reactions on stable isotopes in the mass range $90 \leq A \leq 210$. The likelihood of producing a dineutron in the outgoing channel was found to have two maxima for nuclei with $A \approx 120$ and $A \approx 170$. Although the \tcmdineutron reaction is therefore not within the optimal mass range for dineutron formation, the calculations nevertheless identify it as a possible channel for dineutron formation.

\begin{figure}
  \centering
  \includegraphics[width=1\linewidth]{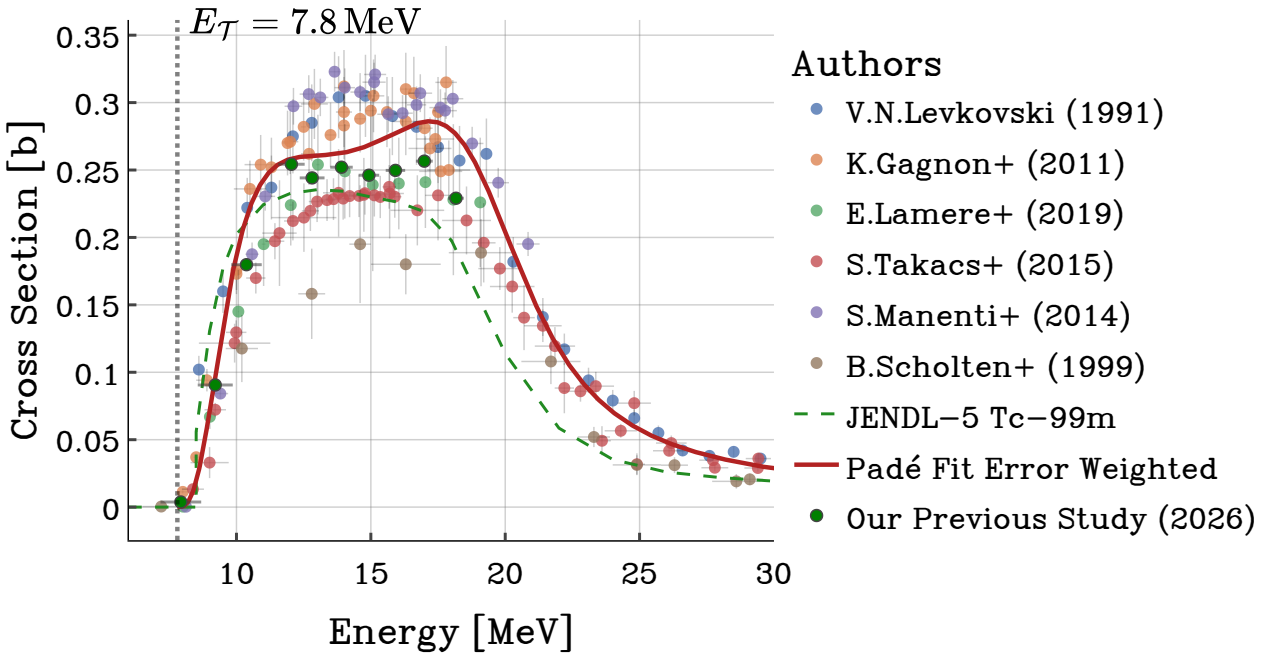}
  \caption{Selected cross-section data for the \tcmnormal reaction from the EXFOR and JENDL-5 database \cite{EXFOR,JENDL}, with the data from our previous study in dark green \cite{DellepianeTcPaperSubmitted} and an error weighted Padé fit in red. Some of the EXFOR datasets were excluded due to very large incident proton energy uncertainties or very large deviations from other datasets in the low energy region.}
  \label{fig:Tc99m_cs_exfor}
\end{figure}

Figure \ref{fig:Tc99m_cs_exfor} shows selected EXFOR \cite{EXFOR} and JENDL-5~\cite{JENDL} cross-section data for the \tcmnormal reaction, together with data from a previous study within our group~\cite{DellepianeTcPaperSubmitted} and a weighted Padé fit to the data.
\FloatBarrier

The existing cross-section database contains only one measurement below the reaction threshold of \mbox{$\Eth = \siMeV{7.8}$}. Scholten~et~al.~\cite{scholtenExcitationFunctionsCyclotron1999a} reported a cross section of \SI{0.4(1)}{\milli\b} at a proton energy of \siMeV{7.2(7)}, but reported this data without further comment.

The present work extends the cross-section measurements into this previously sparsely investigated low energy region, with the aim of characterising the observed sub-threshold \tc production and investigating the possibility of a bound-dineutron reaction channel.

\section{Experimental Setup and Methodology}
The measurements were performed at the Bern Medical Cyclotron (BMC) laboratory, located at the Bern University Hospital (Inselspital). The accelerator is a commercial IBA Cyclone 18/18 high-current cyclotron, accelerating protons to a kinetic energy of \siMeV{18} for the production of medical isotopes and research purposes \cite{bracciniNewBernPET2013d,andersFacilityRadiationHardness2022c}.

The experimental setup is based on the methodology previously established by our group for proton-induced cross-section measurements at the BMC \cite{dellepiane_research_2021}. Aspects specific to the present work are described in more detail below.

The cyclotron bunker and the research bunker are connected by a \SI{6.5}{\m}-long Beam Transfer Line (BTL), equipped with two quadrupole doublets for beam focusing. The BTL features several beam diagnostic tools, one of which is the UniBEaM detector, a non-destructive two-dimensional beam profiler~\cite{unibeam, unibeam_dpace}. It was used to verify the beam profile and to centre the beam on the target.

The produced activities were measured using an N-type High Purity Germanium (HPGe) detector (Canberra GR2019), connected to a preamplifier and a Lynx digital signal analyser.
The efficiency calibration of the HPGe detector followed international standards~\cite{HPGe_cal}. A multi-peak $\gamma$ calibration source containing $^{57}$Co, $^{60}$Co, $^{85}$Sr, $^{88}$Y, $^{109}$Cd, $^{113}$Sn, $^{137}$Cs, and $^{241}$Am was used. The calibration source had the same size and geometry as the irradiated targets. The measurements were performed at distances of up to 10~cm from the detector using a custom acrylic-glass ladder with 1~cm spacing between levels. For each distance, the efficiency as a function of $\gamma$-ray energy was fitted using a parametric least-squares method. Past studies showed that the efficiency uncertainty of this calibration is below 3\%~\cite{duranHalflifeMeasurement44Sc2022, jugetActivityMeasurement44Sc2023}.

The $\gamma$-ray spectra were recorded with Genie2k~\cite{Genie2k} for single measurements and with the Microsoft Excel application Excel2Genie~\cite{Excel2Genie} for repeated measurements over time. The acquired spectra were converted to a text-based format and analysed using custom Python scripts. 
For the purposes of this work, only two isotopes produced during irradiation are relevant: \tc and \mo.

\tc has a half-life of \SI{6.0072(9)}{\hour} and decays via isomeric transition to \ce{^{99}Tc}. It has only one significant $\gamma$ line at \SI{140.511(1)}{\keV} with a branching ratio of \mbox{$I_{\gamma} = \SI{89(4)}{\percent}$}. The only other relevant decay is that of \mo which has a half-life of \SI{65.924(6)}{\hour} and decays via $\beta^-$ mode to \tc. It emits two strong $\gamma$ lines at \SI{366.421(15)}{\keV} and \SI{739.500(17)}{\keV} with branching ratios of \SI{1.200(24)}{\percent} and \SI{12.20(16)}{\percent}, respectively \cite{nuclearDataSheetsForA99}.

\subsection{Target Preparation}
\begin{figure}
  \centering
  \begin{subfigure}[b]{0.4375\linewidth}
    \centering
    \includegraphics[width=\linewidth]{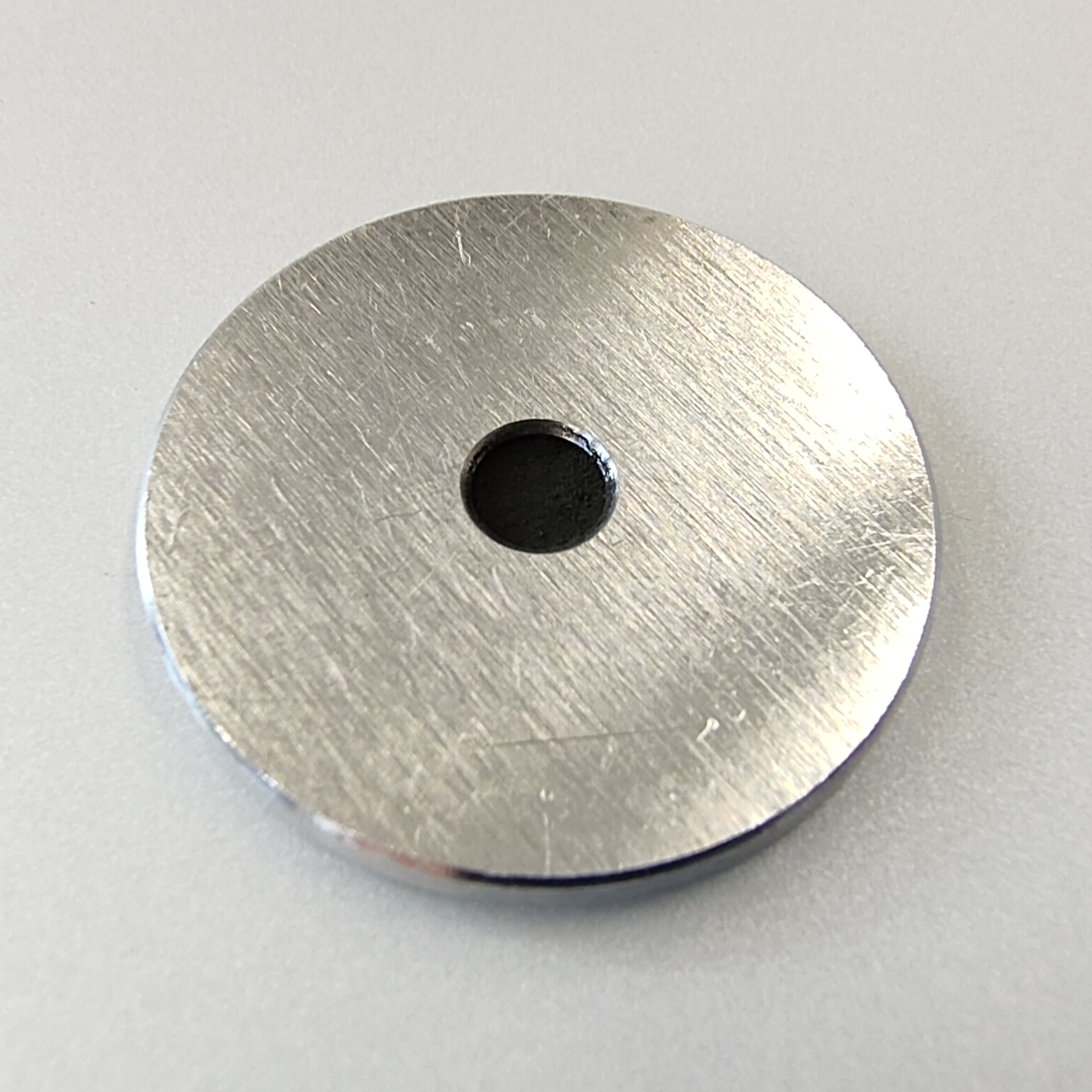}
    \caption{Open target coin.}
    \label{fig:coin_open}
  \end{subfigure}
  \hfill
  \begin{subfigure}[b]{0.44\linewidth}
    \centering
    \includegraphics[width=\linewidth]{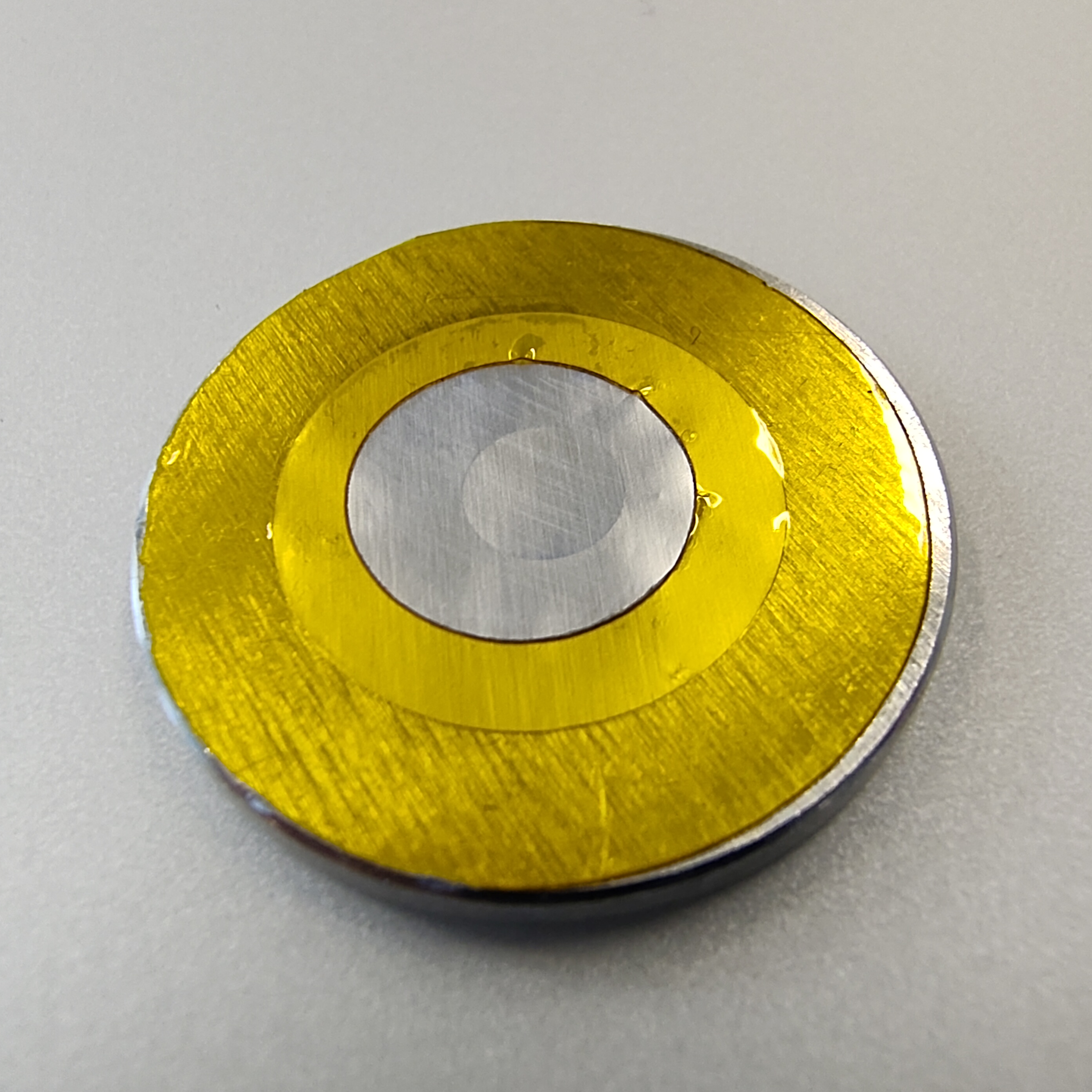}
    \caption{Sealed target coin.}
    \label{fig:coin_sealed}
  \end{subfigure}
  \caption{Photographs of a target coin before and after sealing. The open coin (a) shows the target material placed inside the target pocket, while the sealed coin (b) is covered with an aluminium foil cover secured by Kapton tape.}
  \label{fig:coin_sample}
\end{figure}

The target preparation involves depositing the material in a thin layer on a coin-shaped aluminium backing. The target material in powder form was mixed with ethanol and then deposited into the small target pocket (around \SI{4}{\mm} in diameter) of the coin. After evaporation of the ethanol, the material forms a thin layer within the pocket of the coin. The mass of the target material was determined by weighing the coin before and after material deposition using an analytical balance (Shimadzu AUW120D), with a readability of \SI{0.01}{\milli\g} and a repeatability of \SI{0.02}{\milli\g}. Figure~\ref{fig:coin_sample} shows such a target coin where the deposited material is visible and after the coin has been sealed, respectively. The sealed coin was then placed in a target station equipped with a secondary electron suppression ring, allowing the proton beam current deposited on target to be measured accurately.

The enriched target material was independently characterized with Inductively Coupled Plasma Mass Spectrometry (ICP-MS) at the Department of Chemistry, Biochemistry and Pharmaceutical Sciences (DCBP) of the University of Bern. The resulting isotopic composition is shown in Table \ref{tab:mo100_comp}. The final molar mass of the target material was calculated as a weighted average of the isotopic masses and abundances, resulting in \mbox{$m_{\mathrm{mol}} = \SI{99.901(20)}{\g\per\mol}$}.

\begin{table}
\begin{tabular*}{\tblwidth}{@{}LLL@{}}
\toprule
Isotope       & Mass [u]        & Fraction [\%] \\
\midrule
\ce{^{92}Mo}  & 91.90680715(17) & 0.0095(24)  \\
\ce{^{94}Mo}  & 93.90508359(15) & 0.010(5)    \\
\ce{^{95}Mo}  & 94.90583744(13) & 0.0117(22)  \\
\ce{^{96}Mo}  & 95.90467477(13) & 0.013(5)    \\
\ce{^{97}Mo}  & 96.90601690(18) & 0.02320(30) \\
\ce{^{98}Mo}  & 97.90540361(19) & 0.186(4)    \\
\ce{^{100}Mo} & 99.90746798(32) & 99.747(19)  \\
\bottomrule
\end{tabular*}
\caption{Isotopic masses and composition of the enriched \ce{^{100}Mo} target material analysed with ICP-MS at the DCBP of the University of Bern. The isotopic masses are taken from the atomic mass evaluation AME 2020 \cite{AME2020_1, AME2020_2}.}
\label{tab:mo100_comp}
\end{table}

\subsection{Beam Energy Degradation}\label{sec:beam_E}
\begin{figure}
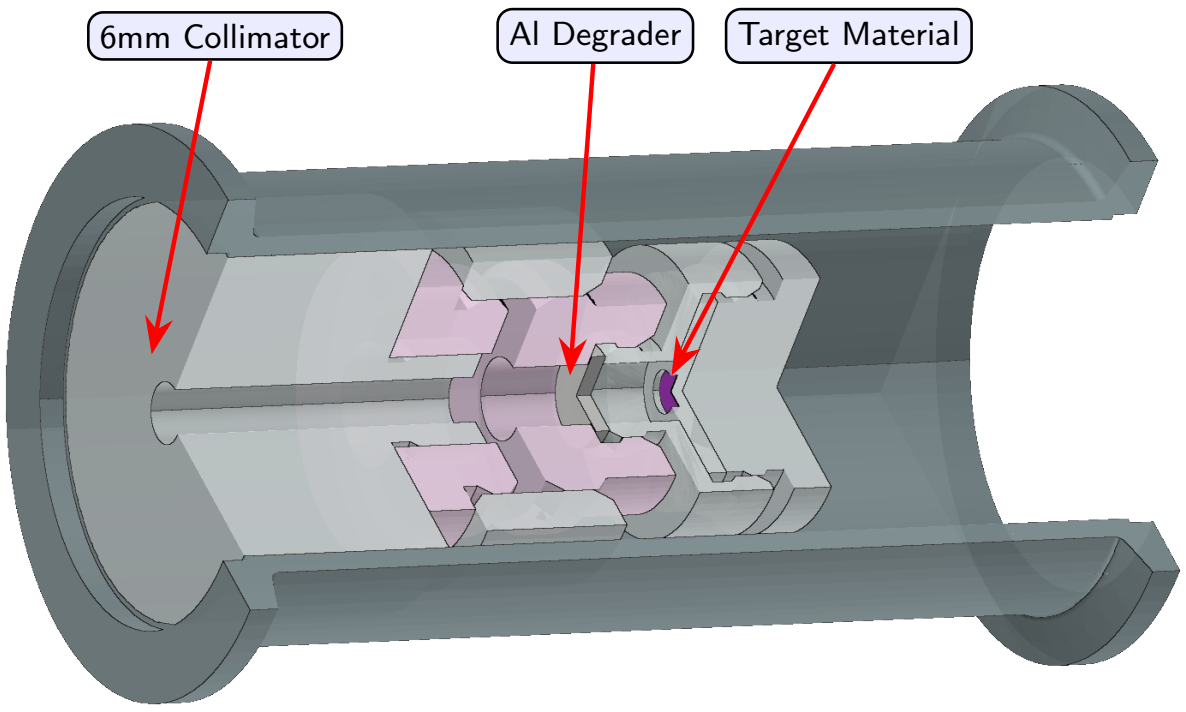

    \centering
    \includestandalone[width=1.0\linewidth]{img/fluka-geometry/fluka-geometry}
    \caption{Geometry of the target station rendered by the Flair-Geoviewer. The proton beam enters from the left and is degraded by the aluminium foils before hitting the target coin.}
    \label{fig:sim_geom}
\end{figure}

The \siMeV{18} protons extracted from the cyclotron were degraded to the relevant energy range using a stack of aluminium foils. Proton interactions with the collimator and degrader foils also result in the production of secondary neutrons, which can also interact with the target material. In order to estimate the energy distribution of protons and secondary neutrons incident on the target material, simulations were performed using the Monte Carlo Code FLUKA~\cite{battistoniOverviewFLUKACode2015b, ahdidaNewCapabilitiesFLUKA2022a} and its advanced graphical user interface Flair~\cite{donadonFLAIR3RecastingSimulation2024a}.
In this simulation, the CAD geometry of the target station assembly was converted using the provided geometry mesh utilities and then imported into FLUKA using its new unstructured mesh import capabilities~\cite{UnstructuredMeshesUtils}. The geometry rendered by the Flair-Geoviewer is shown in Figure~\ref{fig:sim_geom}.

This imported geometry was then extended with traditional boolean geometry elements to enable the programmatically scripted parametrization of two parameters: the thickness of the aluminium degraders $x$ and the initial proton beam energy $\bar{E}_i$.

To define the uncertainty, $u_E$, of the final degraded proton energy on target, two contributions are considered: the systematic uncertainty $u_\mathrm{sys}$ in the mean degraded energy and the energy spread caused by proton straggling in the degrader material, $\sigma_{E}$.
Both contributions are obtained from the FLUKA simulations. The systematic uncertainty $u_\mathrm{sys}$ represents the variation in the mean degraded energy due to the uncertainties on the initial proton beam energy $u_{\bar{E}_i}$ and the aluminium degrader thickness uncertainty $u_{x}$. By varying these input parameters within their uncertainty range this systematic uncertainty can be quantified.

The FLUKA simulation was performed using the default PRECISIO physics settings, with the addition of some biasing techniques to improve the statistics of the neutron spectra on target. The simulations used to obtain the neutron spectra and those used to extract the proton energy distributions were performed separately, using different input cards. Consequently, the biasing techniques were disabled in the simulations used to obtain the proton energy distributions. For each target, three different cases $c$ (minimal, nominal, maximal) were simulated using the respective input parameter sets described in Table~\ref{tab:simulation_param_sets}.

\begin{table}[pos=H]
\centering
\begin{tabular*}{\tblwidth}{@{}LLL@{}}
\toprule
Simulation Case $c$   & $\bar{E}_{i, c}$ [\siMeV{}]    & $x_c$ [\simu{}] \\
\midrule
min                   & $\bar{E}_i - u_{\bar{E}_i}$    & $x + u_x$       \\
nom                   & $\bar{E}_i$                    & $x$             \\
max                   & $\bar{E}_i + u_{\bar{E}_i}$    & $x - u_x$       \\
\bottomrule
\end{tabular*}
\caption{Input parameter sets used for the FLUKA simulations to determine the systematic uncertainty $u_\mathrm{sys}$. The minimum and maximum cases correspond to the combined variation of the initial proton beam energy and aluminium degrader thickness in opposite directions, resulting in the minimum and maximum degraded proton energies, respectively.}
\label{tab:simulation_param_sets}
\end{table}

Several different degraders were used, and their respective thickness was measured to be \simu{25.9(2)}, \simu{126.4(9)}, \simu{199.7(1.1)} and \simu{295.8(1.7)}. Additionally, the aluminium coin cover had a measured thickness of \simu{10.9(1)}. For each target, multiple degrader foils of varying thickness were stacked to reach the desired energy. The final degrader thickness $x$ is then the sum of all the individual degrader foils and the coin cover foil. For each individual foil, its measurement uncertainty was considered, and the total uncertainty $u_x$ of each degrader foil stack $x$ was then calculated using Gaussian error propagation, resulting in a total uncertainty range of $\sim \SIrange{1}{5}{\percent}$, depending on the configuration.

Although the nominal proton energy of the BMC is \siMeV{18}, the actual energy varies slightly and depends on chosen cyclotron parameters, such as stripper angle and main coil current. It also varies across cyclotron maintenance periods, during which some mechanical components of the machine may be replaced. The beam energy of the BMC has been studied as a function of the cyclotron operational parameters and using different methods, such as multi-leaf Faraday cup, magnetic deflection, and most recently stacked foil activation \cite{campajolaMeasurementProtonBeam2019a, gottsteinBeamEnergyMeasurement2026, haffnerStudyExtractedBeam2019c, nesterukMeasurementBeamEnergy2019b, nesterukSystemOnlineBeam2018a}. To account for the energy uncertainty in our initial beam energy a weighted average $\bar{E}_1$ of all published results was performed using their individual uncertainties as weights $\omega_k = 1/\sigma_k^2$, giving the measurements $k$ with lower uncertainty more significance. The systematic variation $u_{\bar{E}_1}$ of $\bar{E}_1$ is the standard deviation of all the measurements, representing the total expected variation. The resulting weighted average of the initial proton beam energy is $\bar{E}_1 = \siMeV{18.24(25)}$.
This value was used as the initial proton beam energy for most of the irradiated targets, except for two more recently acquired measurements performed within the same maintenance period and with well known cyclotron parameters, for which an up-to-date beam energy measurement was available. These are of particular interest as they have a much lower uncertainty on the initial beam energy. This recent energy measurement was performed using the a stacked foil method together with a Bayesian analysis as described in a recent publication of our group \cite{gottsteinBeamEnergyMeasurement2026}. The resulting initial proton beam energy is $\bar{E}_2 = \siMeV{17.98(6)}$.

The resulting proton energy distributions on target were then fitted with a Gaussian distribution for each simulation case $c$ to extract the mean energy $\mu_c$ and standard deviation $\sigma_{E, c}$ of the degraded proton beam.

The two contributions to the uncertainty can now be quantified from the fitted distributions as

\begin{equation}
    u_{\mathrm{sys}} = \frac{1}{2} \, (\mu_{\mathrm{max}} - \mu_{\mathrm{min}}) \quad \text{and } \quad \sigma_E = \sigma_{E, \mathrm{nom}} \, .
\end{equation}

Assuming that the systematic uncertainty and the energy spread due to proton straggling are statistically independent, the total uncertainty is obtained by adding the two contributions in quadrature:
\begin{equation}\label{eq:final_energy_unc}
u_E = \sqrt{u_{\mathrm{sys}}^2 + \sigma_{E}^2} \, .
\end{equation}

\noindent
The final degraded proton beam energy for each configuration is then expressed as $E = \mu_{\mathrm{nom}} \pm u_E$.

\subsection{Cross-Section Calculation}
To relate the nuclear reaction cross section to the measured activity, the standard activation equation is used, which can be expressed as shown in Equation~\ref{eq:cs}. This equation assumes that the proton beam incident on the target coin has a uniform beam profile and therefore we can use the average flux density to calculate the cross section. The uniformity of the beam over the \SI{6}{\mm} diameter beam spot under the desired cyclotron operating conditions was verified using Gafchromic films, with variations of approximately 1\%.
\begin{equation}\label{eq:cs}
  \sigma = \frac{A(\tEoB)}{\lambda} \, \frac{q \, S}{Q} \, \frac{M_\mathrm{mol}}{m \, N_\mathrm{A} \, \beta \, \eta} \, f_\mathrm{c}\ ,
\end{equation}
where \tEoB is the time at the End of Beam (EoB), $A(\tEoB)$ is the activity of the produced isotope at EoB, $\lambda$ is the decay constant of the produced isotope, $q$ is the elementary charge of a proton, \mbox{$S = d^2\pi/4$} is the area of the beam spot defined by the \mbox{$d = \SI{6.0(1)}{\mm}$} diameter collimator, $m$ and $M_\mathrm{mol}$ represent the mass and molar mass of the target material respectively, $N_\mathrm{A}$ is Avogadro's constant, $\beta$ is the isotopic abundance of the target isotope and $\eta=1$ is the stoichiometric number. $Q$ is the total charge delivered during irradiation and is described as 
\begin{equation}
    Q = \int_{\tSoB}^{\tEoB} I(t)\,\mathrm{d}t \, ,
\end{equation}
where \tSoB is the start of beam time and $I(t)$ is the current measured on target at time $t$. $I(t)$ is precisely and accurately measured for each target during the irradiation through the biased target station current measurement.

The correction factor $f_\mathrm{c} \geq 1$ accounts for the decay of the produced activity during irradiation. Since the production rate $P(t)$ is proportional to the beam current $P(t) \propto I(t)$, $f_\mathrm{c}$ can be defined as
\begin{equation}\label{eq:f_c}
  f_\mathrm{c} = \frac{\int_{\tSoB}^{\tEoB} I(t)\,\mathrm{d}t}{e^{-\lambda \Delta t}\int_{\tSoB}^{\tEoB} e^{\lambda t}\, I(t)\ \mathrm{d}t} \quad \text{with}\quad \Delta t = \tEoB - \tSoB\ ,
\end{equation}
where the proportionality factor cancels out.

This definition of the correction factor accounts for unstable beam conditions during irradiation. For a constant current $I(t)=I$ it reduces to the well known correction factor $\lambda \, \Delta t / (1 - e^{-\lambda \,\Delta t})$.

\subsection{Contaminating Reaction Pathways}\label{sec:reaction_pathways}
The final \tc activity that will be used to calculate the cross section of the \tcmdineutron  reaction is a derived quantity that is corrected for all known contaminating reaction pathways. These corrections are needed to ensure that the quoted \tc activity actually reflects only the production of \tc via the dineutron reaction.
There are several contaminating reaction pathways that may lead to an overestimation of the \tc activity. Therefore, one has to quantify this additional activity and correct for it.

The interaction of the proton beam with the aluminium collimator and degrader foils produces a significant amount of secondary neutrons, mostly via the \ce{^{27}Al(p,n)^{27}Si} reaction. This can also be verified by the simulated neutron flux on target extracted from the FLUKA simulation described in Section \ref{sec:beam_E}. These neutrons can then further interact with the target material and produce \ce{^{99}Mo} via neutron-induced reactions, which in turn decays to \tc. In this work, the typical proton beam current of one irradiation was $\approx \SI{100}{\nano\ampere}$ (corresponding to \SI{2.2e12}{\p / (\s \ \cm^2)}) during $\approx \SI{20}{\min}$, which according to FLUKA simulations generates $\approx \SI{1.5e5}{\n / (\s \ \cm^2)}$ on target over the energy range of \SIrange{0.01}{12}{\MeV}.
Considering all other relevant reactions at this energy, decay channels, and the isotopic composition of the target material, the following competing production channels for \tc were identified:
\begin{align}
    \mathrm{^{98}Mo(p,\gamma)^{99m}Tc}                            \tag{R1} \label{rxn:mo98_pg}   \\
    \mathrm{^{100}Mo(n,{2n})^{99}Mo\, \longrightarrow\, ^{99m}Tc} \tag{R2} \label{rxn:mo100_n2n} \\
    \mathrm{^{98}Mo(n,\gamma)^{99}Mo\,\longrightarrow\, ^{99m}Tc} \tag{R3} \label{rxn:mo98_ng}   \\
    \mathrm{^{100}Mo(p,d)^{99}Mo\,    \longrightarrow\, ^{99m}Tc} \tag{R4} \label{rxn:mo100_pd}
\end{align}

\begin{figure}[pos=H]
  \centering
  \includegraphics[width=1\linewidth]{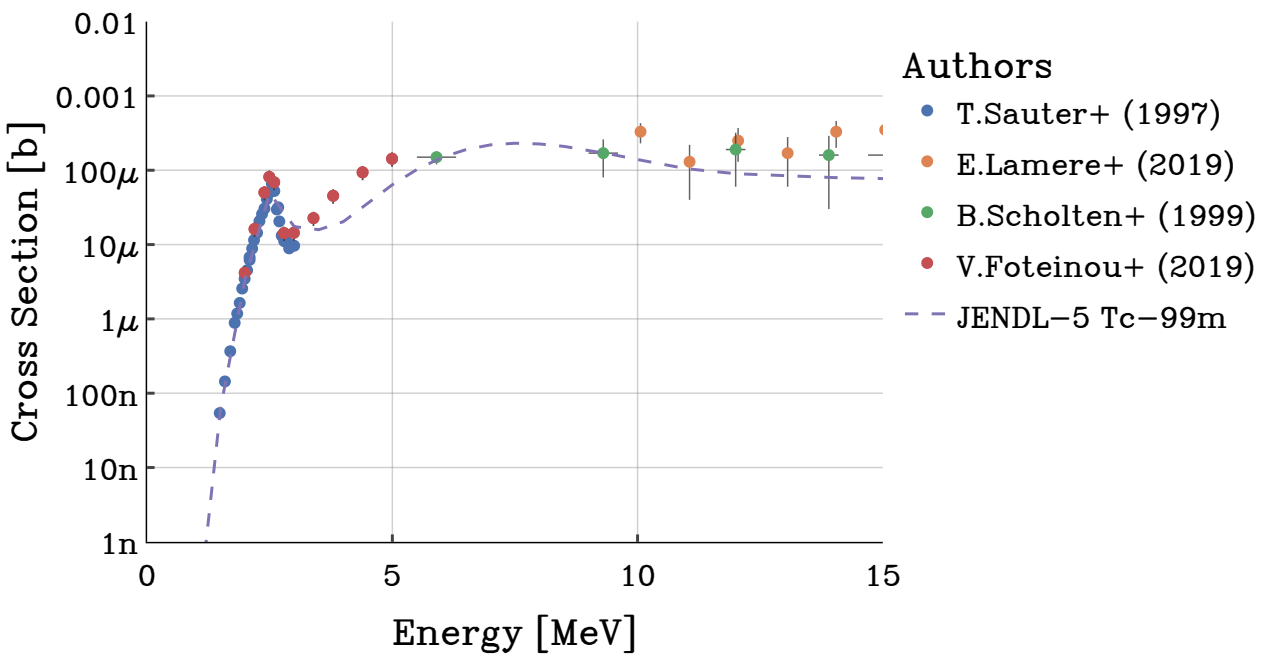}
  \caption{Available cross-section data for the \mbox{$\mathrm{^{98}Mo(p,\gamma)^{99m}Tc}$} reaction from the EXFOR database \cite{EXFOR}. The dashed line shows JENDL-5 data for the same reaction \cite{JENDL}. }
  \label{fig:Mo98_to_Tc99m_cs_data}
\end{figure}

The first reaction \ref{rxn:mo98_pg} is a direct production channel for \tc, but it has a comparatively low cross section at these energies and is further suppressed by the low abundance of \ce{^{98}Mo} in the target material (see Table \ref{tab:mo100_comp}). Yet, using EXFOR and JENDL-5 data for this reaction, one can quantify the contribution of this reaction to the observed \tc activity and correct for it by rearranging Equation~\ref{eq:cs} for $A(\tEoB)$, setting \mbox{$A(\tEoB) = \Amog$} and replacing $\beta$ with the isotopic abundance of \ce{^{98}Mo}. Figure~\ref{fig:Mo98_to_Tc99m_cs_data} shows the available cross-section data for this reaction. Since the JENDL-5 and experimental EXFOR data are in good agreement for this reaction, the interpolated JENDL-5 data was used for this calculation.

All other reactions \ref{rxn:mo100_n2n}, \ref{rxn:mo98_ng} and \ref{rxn:mo100_pd} are indirect production channels for \tc, where the produced \mo decays to \tc with a half-life of around 66 hours. This means that the observed \tc activity at early times after irradiation is mainly due to the direct production channels, while at later times the contribution of the indirect production channel becomes more significant. This behaviour can be described by the Bateman equations for a decay chain of two isotopes. Equation \ref{eq:bateman} shows the Bateman equation for the activity of the daughter isotope (in this case \tc) as a function of time, where \Amo and \Atc are the initial activities of the parent and daughter isotopes at time $t=\tEoB$, and \lmo and \ltc are their respective decay constants:

\begin{equation}\label{eq:bateman}
  \Atc(t) = \frac{\ltc \Amo}{\ltc - \lmo} \left(e^{-\lmo t} - e^{-\ltc t}\right) + \Atc \,e^{-\ltc t}\ .
\end{equation}

The induced activities of \ce{^{99}Mo} are very low ($\approx\SI{0.1}{\becquerel}$, see Table~\ref{tab:tabulated_results}) and, due to the similarly low branching ratios \mbox{($\lesssim 12\%$)}, direct decay peaks of \ce{^{99}Mo} cannot be observed within the acquisition times of the measured gamma spectra. Another challenge is that the \tc activity is also low \mbox{($<\SI{1}{\becquerel}$)}. The long acquisition times required to obtain measurable peak areas (around three hours or more) are comparable with the \tc half-life of about 6 hours. Therefore, the decay during acquisition cannot be neglected, and the activity evolution of the $\mathrm{^{99}Mo\,\rightarrow\, ^{99m}Tc}$ decay chain must be considered.

To account for both of these issues, the Bateman equation is integrated over the acquisition time. By performing this integration, the actual quantity measured by the gamma detector, namely the total number of accumulated counts during the acquisition, can be accurately modelled. A sequence of spectra is acquired for each sample over the course of several hours after irradiation. For each individual spectrum, the activity \Atc is extracted and an average count rate is calculated. By then fitting the measured average count rates with an integrated Bateman equation, the EoB activities $\Amo$ and $\Atc$ can be extracted for the two isotopes individually. Equation~\ref{eq:integrated_bateman} shows the integrated Bateman equation for a decay chain of two isotopes expressed in terms of total number of decays~$D_j$ expected within a given time interval $[t_j, t_j+t_{j,\mathrm{r}}]$, where $t_{j,\mathrm{r}}$ is the real time elapsed since the start of the spectrum acquisition and $j$ is the index of the measurement.

\begin{equation}\label{eq:integrated_bateman}
  \begin{split}
    D_j &= \int_{t_j}^{t_j+t_{j,\mathrm{r}}} \Atc(t) \,\mathrm{d}t \\
        &= \frac{\ltc \Amo}{\ltc - \lmo} \Bigg( \frac{\expb{-\lmo t_j}}{\lmo}\Bigl(1 - \expb{-\lmo t_{j,\mathrm{r}}}\Bigr) \\
        &\quad\quad\quad\quad - \frac{\expb{-\ltc t_j}}{\ltc}\Bigl(1 - \expb{-\ltc t_{j,\mathrm{r}}}\Bigr) \Bigg) \\
        &\quad\quad\quad\quad + \Atc \frac{\expb{-\ltc t_j}}{\ltc} \Bigl(1 - \expb{-\ltc t_{j,\mathrm{r}}}\Bigr) \ .
  \end{split}
\end{equation}

Considering the detector efficiency $\epsilon$, branching ratio $I_{\gamma}$ of the observed $\gamma$ line and the detector live time of the acquisition $t_{j, \mathrm{l}}$ one can calculate the expected average count rate $R_{j,\text{avg}}$ for the observed $\gamma$ line as:
\begin{equation}\label{eq:integrated_bateman_fit_func}
    R_{j,\text{avg}} = 
    \underbrace{\frac{C_j}{t_{j, \mathrm{l}}}}_{\text{experimental}}
    =
    \varepsilon \ I_{\gamma} \
    \underbrace{\frac{D_j}{t_{j,\mathrm{r}}}}_{\text{theoretical}}\ ,
\end{equation}
where $C_j$ is the peak area, representing the total number of counts measured in the relevant gamma peak during the acquisition time. The left-hand side of this equation represents the measured quantity, while the right-hand side provides the theoretical description of the physical process, together with the relevant scaling factors.
Fitting the observed count rates for the \SI{140.5}{\keV} $\gamma$ line of interest over time with the integrated Bateman equation (Equation~\ref{eq:integrated_bateman}), the initial activity of the daughter isotope $\Atc$ at time $t=0$ can be extracted. This corresponds to the \tc activity produced during irradiation via the direct production channels.

\subsection{Activity Induced Due to Protons Above Threshold}\label{sec:A_above}

Since the degraded proton energy spectrum is no longer mono energetic, one needs to account for any activity induced by the high-energy tail of the proton beam that exceeds the threshold \mbox{\Eth = \siMeV{7.8}} of the \tcmnormal reaction.

Degraded proton energy spectra normally have a threshold above which there are no protons going through the degrader. In our case, a conservative approximation is to assume that the degraded proton energy distribution can be approximated as a Gaussian, which provides a worst-case estimate for the high-energy tail. This distribution $N_\mathrm{p}(E)$, representing the number of protons per unit energy, can be expressed as:
\begin{equation}\label{eq:N_j}
  N_\mathrm{p}(E) = \mathcal{A} \, \exp\left( -\frac{(E - \mu)^2}{2\sigma_E^2} \right)\ ,
\end{equation}
where $\mu$ and $\sigma_E$ represent the mean energy and the standard deviation (width) of the beam profile in \siMeV{}, respectively. These parameters for each irradiated target ($\mu, \sigma_E$) are extracted from FLUKA simulations, as described in Section~ \ref{sec:beam_E}.
The normalization amplitude~$\mathcal{A}$ ensures that the integral over all energies equals the total number of delivered protons~$N_{\text{p,total}}$:
\begin{equation}\label{eq:A_n}
  \mathcal{A} = \frac{N_{\text{p,total}}}{\sigma_E \, \sqrt{2\pi}} = \frac{Q}{q \, \sigma_E \, \sqrt{2\pi}}\ .
\end{equation}

The total number of protons delivered to the target is given by $N_{\text{p,total}} = Q / q$. The expected activation, resulting solely from protons with energies above the threshold, \Aabove, is defined by the integral over the product of the proton energy distribution and the energy-dependent cross section. For this calculation, we make use of the large amount of existing cross-section data for the \tcmnormal reaction, shown in Figure~\ref{fig:Tc99m_cs_exfor}.

The IAEA provides a recommended fit for this reaction based on selected EXFOR datasets \cite{tarkanyiRecommendedNuclearData2019}. However, the resulting excitation function extends well below the reaction threshold of \SI{7.8}{\MeV}, where the fit uncertainty reaches 100\% and the resulting cross-section behaviour is non-physical, with the cross section value at the lowest energy increasing again. Since our main interest is the cross-section behaviour close to the reaction threshold, we performed our own fit using a different selection of EXFOR datasets. In contrast to the IAEA evaluation, our selection prioritises agreement in the low-energy region, as discrepancies between datasets at higher energies around \SI{15}{\MeV} are less relevant to our analysis. We then approximated the excitation function $\sigma(E)$ using a threshold-constrained squared [4/4] Padé approximant.
The threshold condition was incorporated explicitly through a linear factor to ensure $\sigma(\Eth)=0$. Squaring the function ensured non-negative cross-section values close to the threshold. Below the threshold energy, the fit was set to zero to reflect the expected physical behaviour of the known reaction. The expected activity induced by protons above the threshold can then be calculated as:

\begin{equation}\label{eq:A_above}
  \Aabove = \frac{\ltc}{f_\mathrm{c}} \, \frac{m \, N_\mathrm{A} \, \beta \, \eta}{M_{\text{mol}} \, S} \int_{\Eth}^{\bar{E}_{i}} N_\mathrm{p}(E') \, \sigma(E') \ \mathrm{d}E'\ ,
\end{equation}
where \Eth and $\bar{E}_{i}$  are the integration energy cutoffs, $N_\mathrm{p}(E)$ is the number of protons per unit energy, and $\sigma(E)$ is the energy-dependent cross section based on the Padé fit to existing EXFOR data.

By quantifying $\Aabove$, this contribution can then be subtracted from the total measured \tc activity \Atc, thereby isolating the production yield that originates exclusively from sub-threshold interactions.

\subsection{Corrected Activity at the End of Beam}

The individual contributions described in the previous sections are combined to obtain the final corrected activity $\Atccorr$ at the end of beam, $t=\tEoB$. It is calculated by subtracting the contribution from the \mbox{$\mathrm{(p,\gamma)}$} reaction \ref{rxn:mo98_pg}, \Amog, and the contribution from protons above the threshold, \Aabove, from the total measured \Atc activity obtained from the integrated Bateman fit, which accounts for the contribution from \mo decay via the reactions \ref{rxn:mo100_n2n}, \ref{rxn:mo98_ng} and \ref{rxn:mo100_pd}.

\begin{equation}\label{eq:A_99mTc_t_EoB}
  \Atccorr = \Atc - \Amog - \Aabove \ .
\end{equation}

The uncertainties of the fitted quantities are obtained from the covariance matrix, while the uncertainties of all other quantities are propagated using Gaussian error propagation.

\section{Results}
In total, 10 targets were prepared and irradiated, as listed in Table~\ref{tab:tabulated_results}. The targets are numbered from 1 to 10 and are referred to by these numbers throughout the text and plots. Additionally, an empty coin without enriched target material was irradiated at \siMeV{18.24(25)}, and its $\gamma$-ray spectrum was recorded over \SI{45}{\hour} to verify that the aluminium used to produce the coins does not contain any molybdenum that could contribute to the measured \tc activity. No evidence of $\mathrm{Mo}$-related activity was found in this spectrum.

Figure~\ref{fig:target5_spec_full} shows a typical $\gamma$-ray spectrum recorded approximately \SI{1}{\hour} after irradiation. In addition to the \SI{140.5}{\keV}  peak of interest, the spectrum contains several other prominent lines, including the \SI{511}{\keV} positron-annihilation peak and lines attributed to $\mathrm{^{69}Ge}$ and $\mathrm{^{24}Na}$. The peak at approximately \SI{1732}{\keV} is consistent with the double-escape peak of the \SI{2754}{\keV} $\mathrm{^{24}Na}$ transition, resulting from pair production in the detector. These and other additional activities are attributed to impurities in the target material and the aluminium coin. None of their $\gamma$-ray lines interfere with the \SI{140.5}{\keV} peak of interest.
Furthermore, the direct decay lines of \mo are not observed, as they fall below the sensitivity of our detector, even at these long acquisition times. However, the decay curve of the \SI{140.5}{\keV} line exhibits an effective half-life slightly longer than the expected \SI{6}{\hour} of \tc, indicating parent-daughter decay. Therefore, the \mo activity can only be extracted from the \SI{140.5}{\keV} peak by fitting its decay curve using the integrated Bateman approach described in Section~\ref{sec:reaction_pathways}.

Figure~\ref{fig:target5_spec_zoom} shows a zoomed in view of the region around the $\gamma$ peak at $\SI{140.5}{\keV}$, which is mainly relevant for this work. The presence of a significant \tc $\gamma$ peak is visible, together with a Gaussian-linear background model fit. The peak shown has a peak area of \SI{340(50)} counts, resulting in a statistical significance of $\SI{6.8}{\sigma}$.

\begin{figure*}
    \centering
    \begin{subfigure}[t][5.5cm][t]{0.48\textwidth}
        \centering
        \includegraphics[width=\linewidth]{img/target5_spectrum_example.pdf}
        \caption{Full energy range of a typical HPGe detector $\gamma$-ray spectrum.}
        \label{fig:target5_spec_full}
    \end{subfigure}
    \hfill
    \begin{subfigure}[t][5.5cm][t]{0.48\textwidth}
        \centering
        \includegraphics[width=\linewidth]{img/target5_spectrum_example_zoomed.pdf}
        \caption{Zoomed view around the \SI{140.5}{\keV} \tc peak, including the Gaussian-linear background model fit.}
        \label{fig:target5_spec_zoom}
    \end{subfigure}

    \caption{HPGe detector $\gamma$-ray spectra measured for Target~5 approximately \SI{1}{\hour} after irradiation, with an acquisition time of \SI{3}{\hour}. \ref{fig:target5_spec_full} shows the full energy range, while \ref{fig:target5_spec_zoom} highlights the region of interest showing a statistically significant $\tc$ peak.}
    \label{fig:target5_spectra}
\end{figure*}

Three different experimental conditions were selected to study the different production channels contributing to the observed \tc activity.
Target~5 was irradiated at a degraded proton energy of \siMeV{6.3(7)} and represents our reference condition. It corresponds to the lowest degraded proton energy at which we still measure significant \tc activity compared to the \mo activity.
Target~8 was irradiated at a very low degraded proton energy of \siMeV{4.5(1.0)}, which is expected to be below the threshold of even the \tcmdineutron reaction.
Target~7 was irradiated with a \SI{2}{\mm} aluminium blocker in front of the target, completely stopping the proton beam and allowing only secondary neutrons to reach the target. Under this condition, only the neutron induced channels are expected to contribute to the observed \tc activity.

\begin{figure}[pos=hb]
  \centering
  \includegraphics[width=1\linewidth]{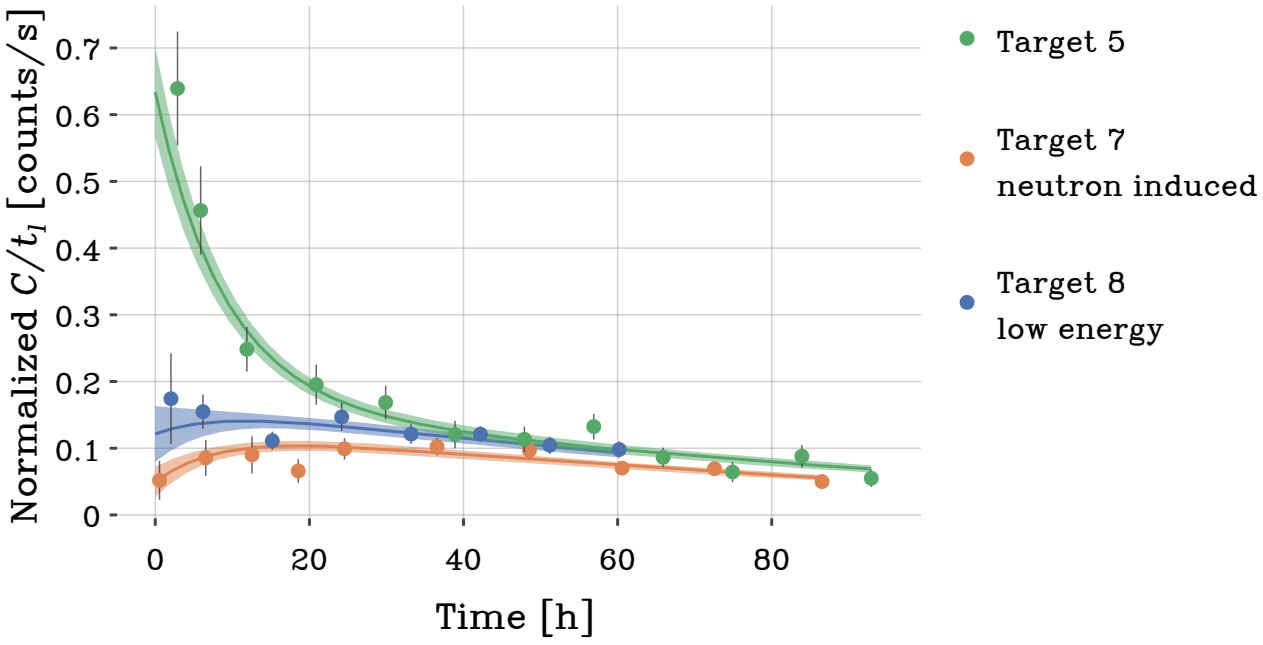}
  \caption{Measured average count rates over time for three targets irradiated under different experimental conditions, normalized by total delivered charge $Q$ and target material mass $m$. The time $t=0$ corresponds to the end of beam time \tEoB. Solid lines show fits using the integrated Bateman equation with averaged $t_{j,\mathrm{r}}$, and shaded regions indicate the fit uncertainty. Targets 5 and 8 were irradiated with degraded proton energies of \siMeV{6.3(7)} and \siMeV{4.5(1.0)}, while Target~7 was irradiated with an aluminium blocker, allowing only secondary neutrons to reach the target.}
  \label{fig:Tc99m_decay_curves}
\end{figure}

The experimentally observed decay curves of the \tc activity for these three targets are shown in Figure~\ref{fig:Tc99m_decay_curves}. The data has been normalized by total delivered charge $Q$ and target material mass $m$.  For each data point, the total number of counts in the \SI{140.5}{\keV} $\gamma$ peak was obtained. The resulting peak area $C_j$ is then divided by the live time $t_{j, \mathrm{l}}$ of the acquisition to obtain the average count rate, as described in Equation~\ref{eq:integrated_bateman_fit_func}. The uncertainties are derived from the covariance matrix of the fit to the relevant gamma peak. The time $t=0$ corresponds to the end of beam time \tEoB. The lines shown in the same colour as the data points represent fits using the integrated Bateman equation with an averaged $t_{j,\mathrm{r}}$, while the shaded regions indicate the corresponding fit uncertainty.

For Target~5, the observed \tc activity at time $t=0$ (i.e., \Atc) is significantly higher than the activity from \mo  $\Amo$, showing that some direct production channel is active below the \tcmnormal reaction threshold. In contrast, the curve of Target~8 shows that, at an energy below the expected threshold of the dineutron reaction, the observed \tc activity is lower than or comparable to the \mo activity. This indicates that this additionally observed direct production channel seen in Target~5 is no longer active and that the observed \tc activity is mainly due to the \mbox{$\mathrm{(p,\gamma)}$} reaction on \ce{^{98}Mo} described previously as reaction~\ref{rxn:mo98_pg}.

For Target~7, where the proton beam is completely stopped, no direct proton-induced production channel is possible. The observed \tc activity is therefore only due to the indirect neutron induced production channels via reactions~\ref{rxn:mo100_n2n} and \ref{rxn:mo98_ng}, resulting in the characteristic build-up of $\tc$ activity due to the longer lived parent isotope \mo.

Together, these three measurements demonstrate that the observed \tc activity over time is consistent with the direct and indirect production channels expected under the respective experimental conditions. Furthermore, this comparison shows that we attributed the involved contaminating reaction pathways correctly and are able to quantify them.

\begin{figure}
  \centering
  \includegraphics[width=1\linewidth]{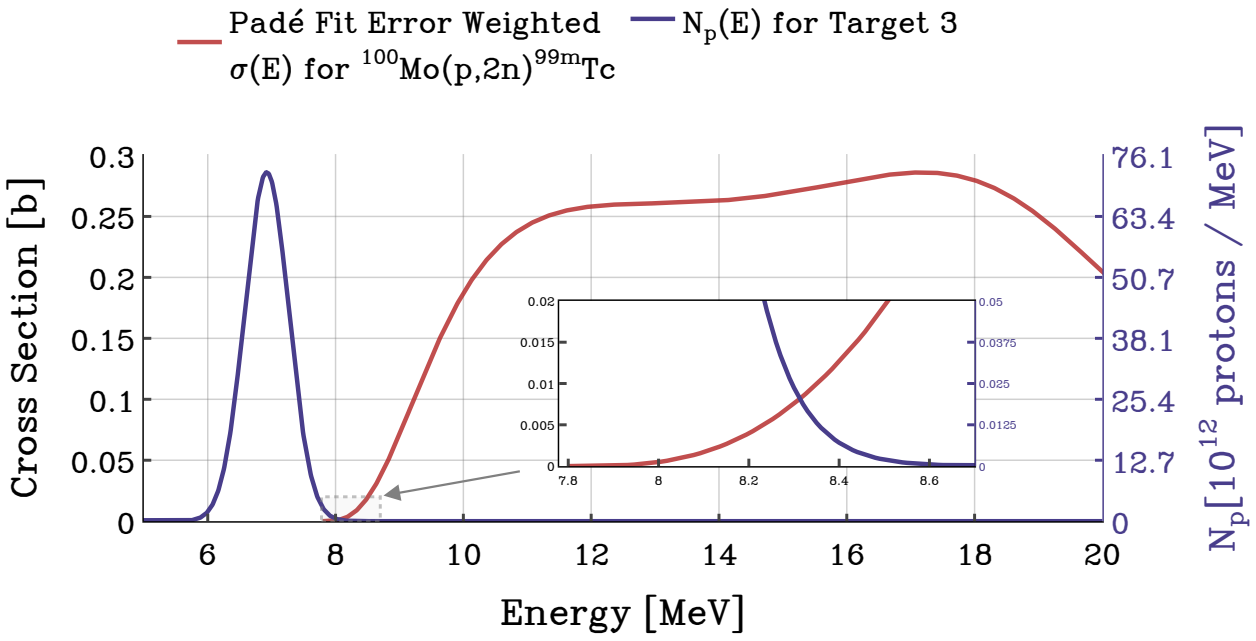}
  \caption{Illustration of the calculation of the activity induced by protons above the reaction threshold, using Target~3 as an example. The red curve shows the error weighted Padé fit to the excitation function $\sigma(E)$, while the blue curve represents the simulated proton energy distribution $N_\mathrm{p}(E)$, as described in Section~\ref{sec:A_above}. The zoomed in insert provides a closer view of the energy region above the reaction threshold \Eth, where both functions contribute to the integral in Equation~\ref{eq:A_above}.}
  \label{fig:pade_fit_with_Np}
\end{figure}

The contribution from protons above the reaction threshold is calculated according to Equation~\ref{eq:A_above}, as described in Section~\ref{sec:A_above}. Figure~\ref{fig:pade_fit_with_Np} illustrates this calculation for Target~3, showing the simulated proton energy distribution $N_\mathrm{p}(E)$ and the fitted excitation function $\sigma(E)$ in the energy region above the reaction threshold. This target was selected as an example because its incident proton energy is close to \Eth which results in a sufficiently large high-energy tail to make the contribution clearly visible in the plot. For this target, the calculated activity induced by protons above threshold \Aabove amounts to \SI{12.0(1.0)}{\percent} relative to the total measured activity \Atc. This contribution decreases for targets irradiated at lower incident proton energies.

The calculated value of \Aabove for targets irradiated close to the reaction threshold depends strongly on the modelling choices for the excitation function $\sigma(E)$ and the proton energy distribution $N_\mathrm{p}(E)$ obtained from the FLUKA simulations. To assess this sensitivity, different parametrizations of the excitation function were investigated, including Padé fits of lower order and spline fits to the available EXFOR data. These choices lead to variations in the calculated contribution relative to the measured activity \Atc, particularly for Targets~2, 3 and 4.

However, this model dependence becomes progressively less significant as the incident proton energy decreases. For Targets~5, 6 and 8, the contribution from protons above threshold remains negligible, and the resulting correction is largely independent of the chosen parametrization. This is particularly important for the interpretation of the results, as the main conclusions and estimation of the dineutron binding energy rely on the results from Targets~5 and 6, for which the above-threshold contribution remains negligible even when different modelling approaches are considered.

\begin{figure}
  \centering
  \includegraphics[width=1\linewidth]{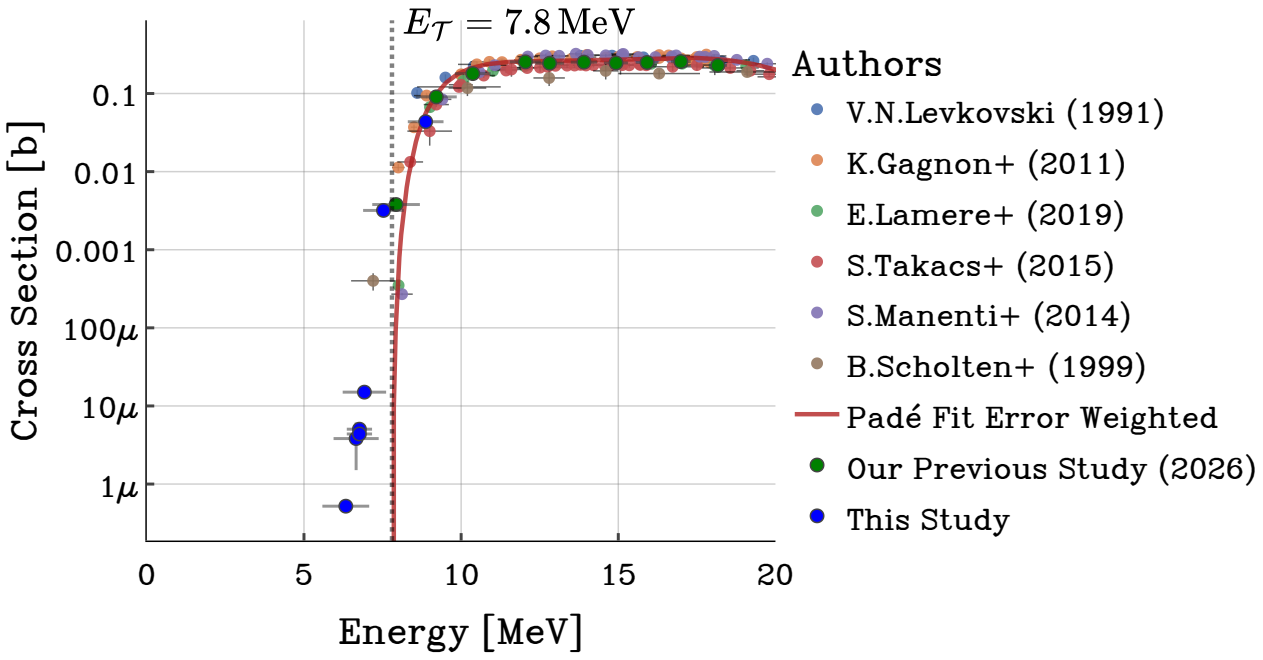}
  \caption{Selected cross-section data for the \tcmnormal reaction from the EXFOR database \cite{EXFOR} and data from our previous study in dark green \cite{DellepianeTcPaperSubmitted}. The solid line shows a error weighted Padé fit to the data, which is used as input for the convolution with the degraded proton energy spectra to calculate the expected activity induced by protons above threshold. The blue data points show the final corrected cross-section values extracted from our measurements, after correcting for the contribution of contaminating reaction pathways according to the method described in Section~\ref{sec:reaction_pathways}.  The vertical error bars are sometimes obscured by the data points.}
  \label{fig:Tc99m_cs_exfor_with_final_corrected}
\end{figure}

Table~\ref{tab:tabulated_results} summarizes the corrected end-of-beam \tc activities \Atccorr for all 10 targets, calculated according to Equation~\ref{eq:A_99mTc_t_EoB}, together with the fitted \mo activities, where available.
Figure~\ref{fig:Tc99m_cs_exfor_with_final_corrected} shows the final corrected cross-section values extracted from our measurements. For data points above the threshold \mbox{$(E>\Eth)$} we assume the cross section to describe the known \tcmnormal reaction, while for data points below the threshold \mbox{$(E<\Eth)$} the measured cross section is attributed to the proposed \tcmdineutron reaction. These results show small but statistically significant cross-section values for the \tcmdineutron reaction below the threshold of \mbox{$\Eth = \siMeV{7.8}$}.

Our data is also in good agreement with the data point below the threshold recorded by Scholten~et~al.~\cite{scholtenExcitationFunctionsCyclotron1999a}, given that the corrections for contaminating reaction pathways are expected to be small ($\approx 2\%$) at this energy.

\begin{table*}
\begin{tabular*}{\tblwidth}{@{}CLLLLLLL@{}} 
\toprule
Target \# & $\bar{E}_{\{1,2\}}$ [MeV]  & $E$ [MeV]      & \Amog contrib. [\%] & \Aabove contrib. [\%] & \Atccorr [Bq] & \Amo [Bq]   & $\sigma_{\mathrm{Tc}}$ [b] \\
\midrule

1         & 18.24(25)                  & 8.9(6)         & 0.00083(8)                 & -                  & 1250(60)      &  -          & 0.044(4)     \\

2         & 18.24(25)                  & 7.5(6)         & 0.0125(9)                  & 7.7(5)             & 109(6)        &  -          & 0.00319(22)  \\

3         & 18.24(25)                  & 6.9(7)         & 2.32(20)                   & 12.0(10)          & 0.87(7)       &  0.007(21)  & 1.50(14)e-05 \\

4         & 18.24(25)                  & 6.7(7)         & 9(5)                       & 4.0(24)           & 0.262(34)     &  0.009(9)  & 3.8(23)e-06 \\

5         & 18.24(25)                  & 6.3(7)         & 38(4)                      & 0.78(9)           & 0.34(6)       &  0.111(7)   & 5.2(10)e-07   \\

6         & 18.24(25)                  & 6.0(8)         & 76(16)                     & 0.042(9)          & 0.07(6)       &  0.131(8)   & 8(7)e-08     \\

7         & 18.24(25)                  & -              & -                          & -                  & 0.000(34)     &  0.102(6)   & -            \\

8        & 18.24(25)                   & 4.5(10)       & 74(40)                     & 2.7(17)e-07       & 0.03(6)       &  0.164(9)   & 3(6)e-08     \\

9        & 18.02(7)                    & 6.8(4)         & 6.6(4)                     & 6.2(4)             & 2.95(5)       &  0.113(8)   & 5.04(29)e-06 \\

10      &  18.02(7)                    & 6.8(4)         & 7.5(4)                     & 7.0(4)             & 2.92(5)       &  0.107(7)   & 4.38(24)e-06 \\
\bottomrule            
\end{tabular*}
\caption{Tabulated results for each target showing incident proton energy $\bar{E}$, the degraded energy $E$ and the contributions of the contaminating reaction pathways to \Atc in percent. \Atccorr corresponds to the corrected activity of \tc at the end of beam according to Equation~\ref{eq:A_99mTc_t_EoB}, \Amo is the \mo activity and $\sigma_{\mathrm{Tc}}$ is the calculated cross section for the \tcmx reaction, , with $x=\{\mathrm{ {2n}}, \, ^2\mathrm{n}\}$. For Target~1, the high-energy tail contribution is not applicable, since the degraded proton energy is above the threshold energy \Eth. For Target~1 and Target~2, the \mo activity was not measured due to the short acquisition times compared to the \mo half life and is therefore not relevant for these targets. Target~7 was irradiated with a full aluminium blocker in front of the target, completely stopping the proton beam and allowing only secondary neutrons to reach the target. Therefore, several entries of the table are not applicable to this target. Target~9 and Target~10 were irradiated at a later time using an up-to-date beam energy measurement with lower uncertainty and known cyclotron parameters, in order to verify the reproducibility and compatibility of the results.
Target~6 and Target~8 were excluded from the results shown in Figure~\ref{fig:Tc99m_cs_exfor_with_final_corrected} because no significant \tc activity remained after correcting for the contributions of the contaminating reaction pathways.}
\label{tab:tabulated_results}
\end{table*}

\section{Conclusions and Outlook}

In this work, we investigated the production of \tc via the \tcmnormal reaction at proton energies well below the reaction threshold of \SI{7.8}{\MeV}. We measured the resulting \tc activity and corrected it for all known contributions from contaminating reaction pathways and other sources. These corrections include the $\mathrm{(p,\gamma)}$ reaction~\ref{rxn:mo98_pg}, the high-energy tail of the degraded proton beam, and the decay of co-produced \mo via reactions \ref{rxn:mo100_n2n}, \ref{rxn:mo98_ng} and \ref{rxn:mo100_pd}. After accounting for these contributions, a statistically significant \tc activity remained at proton energies below the reaction threshold.

To the best of our knowledge, the observation of sub-threshold \tc production cannot be explained by any of the known reaction channels considered in this work. A possible interpretation is the existence of a bound dineutron state enabling the \tcmdineutron reaction, effectively lowering the threshold for \tc production by the dineutron binding energy. Such an interpretation is in agreement with the theoretical prediction by A.B~Migdal \cite{migdalTwoInteractingParticles1973}, who showed that a bound dineutron state can exist within the potential well of a heavy nucleus near its surface.

Based on Target~5, the target irradiated at the lowest incident proton energy for which still a statistically significant \tc activity was measured after all corrections, a lower limit for the dineutron binding energy of \SI{1.5(7)}{\MeV} can be derived according to Equation~\ref{eq:binding_energy}. Combining this result with the upper limit of $\approx \SI{2.5}{\MeV}$, obtained from Big Bang Nucleosynthesis constraints~\cite{knellerEffectBoundDineutrons2004}, the dineutron binding energy can be constrained to

\begin{equation}
    \SI{1.5(7)}{\MeV} \lesssim B_{^2\mathrm{n}} \lesssim \SI{2.5}{\MeV}\ .
\end{equation}
This interval estimate aligns well with the one in \cite{kadenkoFormationBoundDineutrons2024} and refines it. Although these results do not constitute direct proof of the formation of a bound dineutron, they provide experimental evidence consistent with its possible existence and motivate further dedicated experimental and theoretical investigations.

Future measurements at the BMC laboratory should focus on improving the statistical precision by increasing the total charge delivered to the targets. The usage of a water-cooled target station together with an improved, water-cooled degrader setup will allow higher beam currents and enable measurements at even lower proton energies with significantly improved counting statistics, potentially allowing further constraining of the lower limit for the dineutron binding energy. Furthermore, the uncertainty of the proton energy on target could be reduced through dedicated stacked-foil measurements or time-of-flight beam energy measurements. Additionally, the contribution from neutron induced contaminating reaction pathways \ref{rxn:mo98_ng} and \ref{rxn:mo100_n2n} could be reduced by moving the energy degrader farther upstream and replacing the aluminium collimator close to the target with a graphite collimator. Both modifications would reduce the neutron flux on target and therefore minimize neutron induced nuclear reactions in the target material.

Our results suggest the possible formation of a bound dineutron state. Further investigations are underway to reduce statistical uncertainties, minimise contributions by neutron induced reactions,  improve the determination of the beam energy, and constrain the binding energy of the potential dineutron state.

\section{Acknowledgments}
We acknowledge the valuable support of the LHEP engineering and technical staff and the Interfacial Electrochemistry group at the DCBP of the University of Bern. This research project was partially funded by the Swiss National Science Foundation (SNSF) (grant: IZURZ2$\_$224901).

\printcredits

\printbibliography

\end{document}